# Assessing Pressure Loading Strategies in Abdominal Aortic Aneurysms: CFD Hemodynamics versus Uniform Static Pressure

Mohammad Najafidoust [a, 1], Benjamin Fritz Zwick [a, 2], Mostafa Jamshidian [a, 3], Adam Wittek [a, 4], Karol Miller [*a, 5]

[a] Intelligent Systems for Medicine Laboratory (ISML), The University of Western Australia, Perth, WA, Australia

[1] mohammad.najafidoust@research.uwa.edu.au

[2] benjamin.zwick@uwa.edu.au

[3] mostafa.jamshidian@uwa.edu.au

[4] adam.wittek@uwa.edu.au

[* 5] karol.miller@uwa.edu.au

## ABSTRACT

*Assessing abdominal aortic aneurysm (AAA) rupture risk often relies on biomechanical analyses that assume a uniform, constant hydrostatic blood pressure. However, patient-specific anatomies induce complex hemodynamics, potentially generating non-uniform wall pressure distributions. To evaluate the validity of the uniform pressure assumption, we performed steady-state computational fluid dynamics (CFD) analyses on two patient-specific AAA geometries using STAR-CCM+. The resulting spatial pressure distributions at peak systole were quantitatively analysed in MATLAB and compared against a standard 120 mmHg uniform baseline. Despite the presence of complex flow patterns like recirculation and jet impingement, the absolute magnitude of spatial pressure variations was extremely low (maximum spatial ranges of 0.32 and 0.15 mmHg). The maximum local pressure deviation relative to the baseline was negligible (0.26% to 0.12%). Therefore, assuming a constant, uniform pressure load in macroscopic AAA biomechanical simulations is justified.*

## INTRODUCTION

Determining which Abdominal Aortic Aneurysm (AAA) patients require operative intervention and which should undergo routine surveillance represents a significant clinical challenge. Clinical evidence demonstrates that maximum transverse diameter alone is an insufficient predictor of rupture risk (Darling et al., 1977; Galyfos et al., 2020; Nicholls et al., 1998; Wanhainen et al., 2024). Rupture poses a risk when the local wall stress exceeds the local wall strength. Biomechanics may offer a more rigorous approach to resolving this issue (Joldes et al., 2017; Miller et al., 2020). Consequently, computational methods, such as finite element analysis, are increasingly utilised to calculate patient-specific AAA wall stress (Catlin et al., 2025; Fillinger et al., 2003; Fillinger et al., 2002; Leemans et al., 2018; Liddelow et al., 2021; Maier et al., 2010; Singh et al., 2021).

Almost all AAA computational simulations in the literature predominantly rely on the assumption of a uniform static pressure load, significantly reducing computational complexity and enabling rapid, semi-automated structural analyses. (Alkhatib et al., 2021; Jamshidian et al., 2024; Joldes et al., 2017; Miller et al., 2020). Despite the widespread adoption and computational benefits of this assumption, patient-specific aneurysm geometries induce complex fluid kinematics, such as flow deceleration, boundary layer separation, and localised jet impingement (Nagy et al., 2025; Soudah et al., 2013). These hemodynamic phenomena generate spatially varying pressure fields, meaning the true mechanical load acting on the AAA wall is inherently non-uniform.

Previous investigations comparing static structural models to fully coupled fluid-structure interaction (FSI) models have heavily debated the significance of this non-uniformity. Some researchers have reported that including fluid flow yields maximum wall stresses up to 20% higher than static analyses (Scotti et al., 2008), while others found the flow-induced variations resulted in a negligible difference (less than 1%) in peak stress (Leung et al., 2006). To address this critical, unresolved gap and evaluate the validity of the constant wall pressure assumption, we performed a steady-state CFD analysis of blood flow through patient-specific AAA geometries. By quantitatively comparing the spatially varying pressure distributions obtained at peak systole against a uniform baseline loading condition, we aim to definitively establish whether the uniform pressure assumption is justified for macroscopic biomechanical assessments.

# METHODS

## 2.1 Geometry Extraction and Discretisation

One patient was recruited at Fiona Stanley Hospital in Western Australia and the other at the Medical University of Innsbruck, and informed consent was obtained prior to their participation. The study was conducted in accordance with the Declaration of Helsinki, and the protocols were approved by Human Research Ethics and Governance at South Metropolitan Health Service (HREC-SMHS) (approval code RGS3501), Human Research Ethics Office at The University of Western Australia (approval code RA/4/20/5913), and Ethics Committee of Medical University of Innsbruck (approval code 1271/2023). To reconstruct the 3D fluid domains, we processed raw CTA images using 3D Slicer (version 5.8.1) and the BioPARR software pipeline, isolating the inner wall surface (representing the lumen-blood interface) to serve as the external boundary for our CFD analysis (Joldes et al., 2017). The dataset is available online at: https://zenodo.org/records/19182978 (Jamshidian, Wittek, Sekhavat, Alkhatib, et al., 2026; Jamshidian, Wittek, Sekhavat, Mufty, et al., 2026).

We generated the computational grids using a polyhedral mesher coupled with a prism layer mesher within STAR-CCM+. Figures 1a) and b) illustrate the discretisation, demonstrating conformal polyhedral elements adapting smoothly to complex patient-specific curvature. To accurately capture near-wall velocity and pressure gradients critical to wall-loading analysis, we applied five specific parallel prism layers immediately adjacent to the rigid wall boundaries. To ensure grid independence, a mesh convergence study was conducted. We assessed local convergence by comparing total cell counts and extracting absolute pressure values across different mesh densities. Refining the base size from 0.25 mm (136,974 cells) to the finest 0.125 mm mesh (550,919 cells) yielded a change in the normalised root-mean-square error (NRMSE) of just 1.07%, despite a fourfold increase in total cells. Consequently, we selected the 0.25 mm base size, comprising a total of 136,974 cells, as the optimal balance between numerical accuracy and computational efficiency for the analyses.

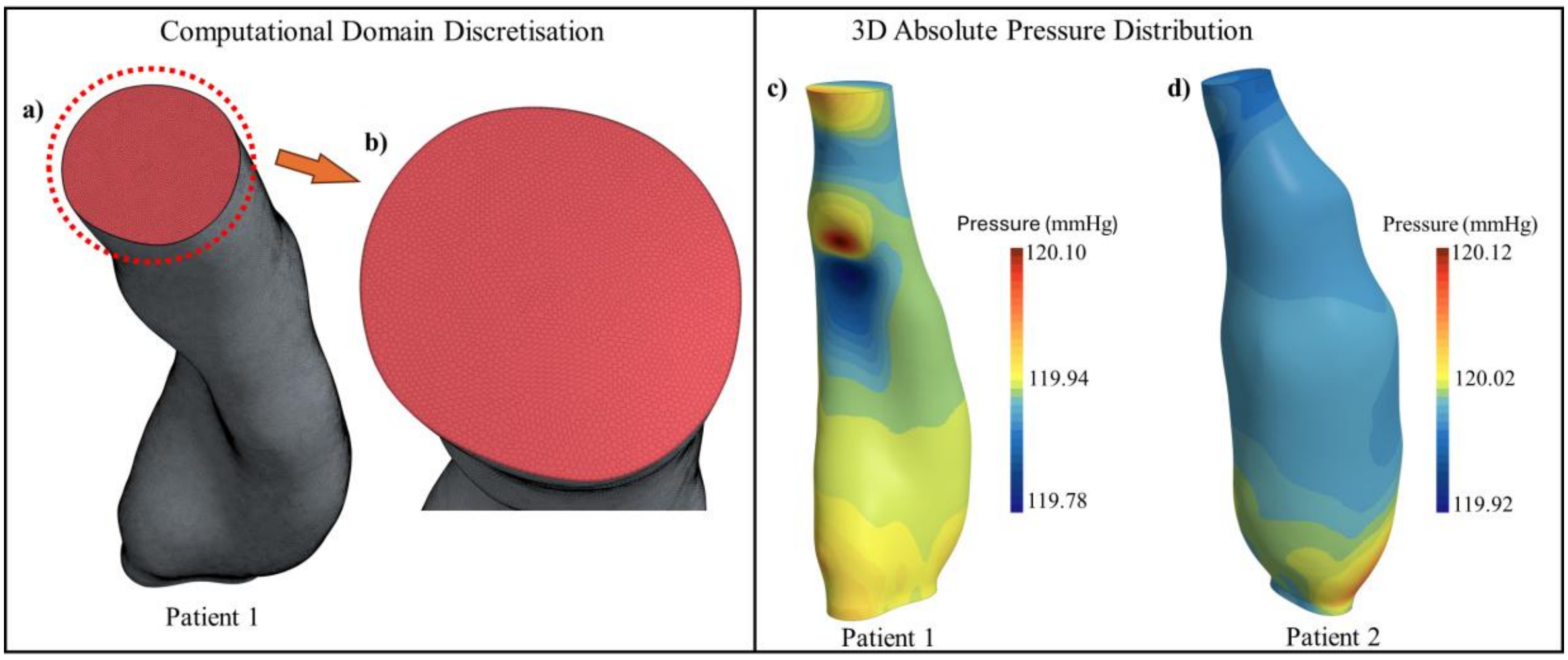

**Figure 1. Computational domain discretisation and spatial pressure mapping at peak systole. a) Exterior surface mesh demonstrating conformal adaptation to patient-specific wall curvature. b) Inlet cross-section detailing the internal polyhedral core and near-wall prism layers. c, d) 3D absolute pressure distributions for Patients 1 and 2 (120 mmHg baseline), highlighting higher-pressure (red) and lower-pressure zones (blue).**

## 2.2 Blood Model and Boundary Conditions

We modelled the blood as an incompressible, Newtonian fluid with a density of 1060 $\mathrm{kg/m^3}$ and a dynamic viscosity of 0.0035 $\mathrm{Pa \cdot s}$ (Zwick et al., 2024). We assumed the flow to be laminar and performed a steady-state CFD analysis to represent the peak systolic phase. At the inlet, we applied a mass flow rate boundary condition. To ensure physiological accuracy across the varying anatomies, we calculated the specific mass flow rate $Q_{\mathrm{in}}$ for each patient geometry based on its respective inlet cross-sectional area (Olufsen et al., 2000). We prescribed a fully developed parabolic velocity profile at the inlet using a custom field function in STAR-CCM+. The spatial velocity distribution was mathematically formulated as a function of the target flow rate and the local radial coordinate ($r$) relative to the maximum radius ($R$), defined by the proportional term $R^2 - r^2$. To conserve the target mass flow, this local velocity term was normalised by its surface integral computed across the patient-specific inlet area. This boundary definition successfully yielded a physiological velocity profile with a peak central velocity of approximately 0.45 m/s, matching findings reported in the literature (Fraser et al., 2008). At the iliac outlets, we prescribed a constant relative static pressure of 0 mmHg. We treated the aneurysm walls as rigid and applied a standard no-slip boundary condition at the fluid-solid interface.

## 2.3 Solution Method

We performed the CFD simulations using the commercial software package STAR-CCM+, which employs the finite volume method for the spatial discretisation of the governing equations. We utilised the segregated solver with the semi-implicit method for pressure-linked equations (SIMPLE) algorithm for pressure-velocity coupling to solve the steady-state Navier-Stokes equations. To ensure numerical stability and accuracy, we monitored the solution convergence by tracking the continuity and momentum residuals throughout the iterative process. We established a strict convergence criterion, considering the flow fields fully resolved when the residuals dropped below 1 e-6.

# RESULTS

## 3.1 Spatial Pressure Distribution on the AAA Wall

To evaluate the mechanical wall loading, we extracted the pressure drop distributions from the STAR-CCM+ simulations and superimposed a baseline peak systolic pressure of 120 mmHg. Figure 1c) and 1d) illustrate the resulting 3D absolute pressure distributions across the two aneurysm geometries. These maps visually confirm that the applied pressure is not perfectly uniform; instead, the pressure field reacts directly to complex flow kinematics. In both patients, flow separation and recirculation zones generate localised lower-pressure regions.

## 3.2 Quantitative Analysis of Pressure Non-Uniformity

We quantified the spatial non-uniformity by extracting two-dimensional pressure profiles along the longitudinal axis of the aneurysms. By evaluating the mean absolute pressure at discrete cross-sections along the streamwise Z-axis, we observed distinct longitudinal pressure drops followed by regions of pressure recovery across both patients. The cross-sectional variance at specific heights quantitatively confirms a non-uniform absolute pressure mapping.

## 3.3 Statistical Evaluation of the Uniform Pressure Assumption

We statistically evaluated the absolute pressure data to determine if the spatial non-uniformity is severe enough to invalidate the standard uniform loading assumption. Although our analysis confirms the presence of complex hemodynamics and localised spatial non-uniformity, the absolute magnitude of these pressure variations is for practical purposes negligible. To rigorously quantify the maximum possible deviation introduced by the uniform pressure assumption, we calculated the maximum spatial pressure range across each aneurysm geometry (Table 1). Across the two samples, the maximum spatial pressure ranges varied from just 0.15 to 0.32 mmHg. Consequently, when evaluating this variance relative to the standard 120 mmHg baseline load, the absolute maximum local deviation generated across both patient models was only 0.26%. Furthermore, the spatial Coefficient of Variation (CoV) remained at 0.02% across both regions of interest. Because this spatial variability is extremely low, we definitively conclude that the assumption of a constant pressure load applied to the aneurysm wall in macroscopic biomechanical analyses is justified.

**Table 1. Quantitative summary of absolute spatial pressure distribution across the patient-specific aneurysm walls at peak systole.**

| Patient | ROI Nodes | Spatial Pressure Mean (mmHg) | Absolute Pressure Min (mmHg) | Absolute Pressure Max (mmHg) | Max Spatial Pressure Range (mmHg) | Max Local Deviation (%) | CoV (%) |
| --- | --- | --- | --- | --- | --- | --- | --- |
| Patient 1 | 114798 | 120.0 | 119.84 | 120.16 | 0.32 | 0.26% | 0.02% |
| Patient 2 | 157254 | 120.0 | 119.97 | 120.12 | 0.15 | 0.12% | 0.02% |

# DISCUSSION & CONCLUSION

The primary objective of this study was to evaluate whether the complex fluid kinematics inherent to AAAs induce spatial pressure variations severe enough to invalidate the standard assumption of uniform wall pressure used in macroscopic biomechanical AAA rupture risk assessment. Through CFD simulations, our results demonstrate that while complex flow phenomena are physically present, their resultant impact on spatial wall loading is negligible. Across two morphologically distinct patient geometries, the maximum local deviation was only 0.26% relative to a standard 120 mmHg baseline load.

These findings provide justification for the computational methodologies predominantly utilised in current highly efficient, semi-automated structural analysis platforms, which rely on uniform static mean pressure (Jamshidian et al., 2024; Joldes et al., 2017). With the spatial Coefficient of Variation remaining at 0.02% across both samples, it is evident that complex flow kinematics do not broadly disrupt the uniformity of macroscopic wall loading. Consequently, our findings strongly align with previous literature (Leung et al., 2006), confirming that as long as the overall magnitude of the pressure is correctly matched, purely spatial non-uniformity of fluid pressure contributes a difference of less than 1% to macroscopic structural loading.

In conclusion, the assumption of a spatially uniform pressure load is mathematically robust and biomechanically justified for patient-specific AAA structural analyses. Resolving the full Navier-Stokes equations via CFD or FSI to map non-uniform pressures yields a maximum local deviation of less than 1%, offering no meaningful diagnostic advantage while requiring vastly greater computational resources. Therefore, future efforts to improve AAA rupture risk stratification may confidently assume uniform pressure distributions on the AAA wall, allowing researchers to focus computational power on resolving patient-specific geometry wall kinematics (Jamshidian et al., 2025).

## ACKNOWLEDGEMENTS

The authors wish to acknowledge funding from the National Health and Medical Research Council (NHMRC, Australia) through Ideas Grant no. APP2001689. Mohammad Najafidoust acknowledges the financial support provided by The University of Western Australia through the Scholarship for International Research Fees (SIRF, No. 75268) and the Intelligent Systems for Medicine Laboratory ISML Scholarship in Vascular Biomechanics (ISMLVB) Scholarship (No. 75251). Contributions of Christopher Wood and Jane Polce, radiology technicians at the Medical Imaging Department, Fiona Stanley Hospital (Murdoch, Western Australia) to patient image acquisition at Fiona Stanley Hospital, and Dr Farah Alkhatib’s (The University of Western Australia) assistance in the acquisition of these images are gratefully acknowledged.

## BIOGRAPHY OF THE AUTHORS

1. *Mohammad Najafidoust received his Master of Engineering Research (MER) in Biomedical Engineering from UNSW. His research interests include soft tissue biomechanics, mathematical modelling, Finite Element Method (FEM), and Magnetic Resonance Elastography. He is currently a member of the Intelligent Systems for Medicine Laboratory (ISML) at UWA, pursuing his PhD in Mechanical Engineering under the supervision of W/Prof. Karol Miller and Prof. Adam Wittek.*

2. *Dr. Benjamin Fritz Zwick is a Research Fellow in the ISML at UWA. He holds a PhD in computational biomechanics from UWA. His academic research is practically grounded by his industry experience in engineering and design. He is a strong advocate for democratising healthcare by utilising open science, open data, and open-source medical technologies. By collaborating with multidisciplinary teams, he leverages his technical expertise to solve complex biomedical challenges and improve global health outcomes.*

3. *Dr. Mostafa Jamshidian is a Research Fellow in ISML at UWA. He has extensive experience in computational modelling and medical data analysis, with a strong focus on high-performance computing applications across both academic and industrial sectors. His research integrates additive manufacturing, materials science, and biomechanics. Prior to joining UWA, Mostafa worked as a Scientist at the Institute of High Performance Computing (IHPC) within Singapore’s Agency for Science, Technology and Research (A*STAR). He holds a PhD from the National University of Singapore (NUS).*

4. *Professor Adam Wittek serves as the Deputy Director of the ISML at UWA. He holds a PhD in Engineering from Chalmers University of Technology and an MSc with distinction in Applied Mechanics from Warsaw University of Technology. His extensive academic research focuses on computational biomechanics, surgical simulation, biomedical engineering, and impact injury analysis and prevention. Alongside his research, he teaches foundational engineering courses in mechanical design and manufacturing. Prior to joining UWA in 2004, he developed an industrial research career with roles in automotive R&D, CAE software development, and occupational safety.*

5. *Winthrop Professor Karol Miller is a Winthrop Professor of Applied Mechanics and the Director of ISML at UWA. Until 2023 he has been a Visiting Professor of Radiology at Harvard Medical School. The overall objective of Karol’s research is to help creating methods and tools which will enable a new exciting era of personalised medicine. Karol's research and teaching have been recognised by multiple awards, including the Humboldt Research Award, NVIDIA GPU Computing Champion Award, the Simulation Industry Association Australia Award, the Sir Charles Julius Medal, and the UWA Student Guild Choice Award.*